\documentclass[pdflatex,sn-mathphys-num]{sn-jnl}

\usepackage{graphicx}%
\usepackage{multirow}%
\usepackage{amsmath,amssymb,amsfonts}%
\usepackage{amsthm}%
\usepackage{mathrsfs}%
\usepackage[title]{appendix}%
\usepackage{xcolor}%
\usepackage{textcomp}%
\usepackage{manyfoot}%
\usepackage{booktabs}%
\usepackage{algorithm}%
\usepackage{algorithmicx}%
\usepackage{algpseudocode}%
\usepackage{listings}%
\usepackage[toc,acronym]{glossaries}
\makeglossaries
\newacronym{AIMC}{AIMC}{Analog In-Memory Computing}
\newacronym{AIS}{AIS}{Axon Initial segment}
\newacronym{AP}{AP}{Action Potential}
\newacronym{ATP}{ATP}{Adenozine Triphosphate}
\newacronym{GHK}{GHK}{Goldman-Hodgkin-Katz}
\newacronym{HH}{HH}{Hodgkin and Huxley}
\newacronym{PID}{PID}{Proportional-Integral-Derivative} 
\newacronym{PSP}{PSP}{Post-Synaptic Potential}
\newacronym{MPT}{MPT}{Membrane Pump Theory}

\begin{document}

\title[Resting potential with Lambert's W function]{Neuron's resting potential and Na/K pump\\can be described by Lambert's W function}


\author{\fnm{J\'anos} \sur{V\'egh}  0000-0002-3247-7810}\email{Vegh.Janos@gmail.com}

\affil{Private researcher, \city{Budapest}, \postcode{1021},  \country{Hungary}}


\abstract{A mathematical method is presented for describing the resting potential of a neuron (and other systems containing a two-component saline solution separated by a semipermeable membrane), its setting and maintenance. The interdependence of intracellular Na and K concentrations (assuming only a constant membrane thickness and external saline composition) fundamentally determines the neuron's resting potential. 
	The relationship between the two concentrations can be calculated using Lambert's W function. Based on this relationship, we explain the goal and implementation of maintaining the resting potential and the operation of the Na/K pumps. We show that the GKH model is actually not a cause but an effect: the operation of ion channels is necessary to maintain equilibrium, and their permeability is set in such a way that the Nernst voltage of the two dominant concentrations counteracts the voltage generated on the capacitor created by the ion layer absorbed on the neuron's membrane. The Lambert's W function can describe the two concentrations in equilibrium. This form of the relationship is valid only for (quasi-)static equilibrium states, since it assumes that the neuron can respond immediately to a change in concentration. A change in one concentration also changes the absorbed charge (and thus the membrane voltage), which forces the neuron to change the other concentration to restore equilibrium. This is achieved by Na/K pumps, which must operate continuously because diffusion is slow.}


\maketitle

\section{Introduction}\label{sec1}

The statement that "the resting membrane potential results
from the separation of charge across the
cell membrane"~\cite{PrinciplesNeuralScience:2013} is only half the truth; we tell the second half in Appendix of~\cite{VeghUnifiedCrossdisciplinaryModel:2026}. 
We defy their statement about the \gls{MPT} theory that "resting ion channels
establish and maintain the resting potential"~\cite{PrinciplesNeuralScience:2013}, page 126: establish no, maintain yes.
Furthermore, that "these concentration differences between the intracellular and extracellular compartments are maintained by specialized ion transporter proteins embedded in the lipid bilayer"~\cite{CellPhysiologySourcebook5th:2026}, page~267: the electrodiffusional processes perform the task.
Our research supports that "the resting membrane potential is the result of the [low intensity] passive flux of individual ion species through several classes of resting channels"~\cite{PrinciplesNeuralScience:2013}.

The claim was questioned as to whether membrane permeability is a primary property for
membrane potential generation; for a review, see~\cite{MembranePotentialPermeability:2024}.
That interpretation leads to causality issues~\cite{HH_Potential_Controversies_2017}. 
Paper~\cite{PumpTheoryCritical:2026} lists several
arguments against the recently dominant Membrane Pump Theory (MPT), summarizing earlier achievements and papers, including decades-old experimental evidence~\cite{lingrevolution:1992} that even dead cells have membrane voltage. (Here comes to light the difference between polarization and charging, and dynamic vs. static charging.) Their listed results
show that five independent lines of argument,
electrostatic dominance, geometric constraints, pump energetics, mathematical inapplicability, and
direct experimental demonstration, converge on the same conclusion: \textit{ionic diffusion driven by
	Na,K-ATPase is not the primary mechanism of membrane potential generation}.
Paper~\cite{SILVERSTEINGoldman:2025} provides a good starting point for reviewing the extensive literature on voltage-gated ion channels and ion pumps, and their role in generating membrane potentials.
Here we show that the resting membrane potential is a well-defined 
function of the major ion concentrations; the ionic gradients are the players, and the ion channels are important but passive agents.

\section{Deriving concentration interdependence}\label{sec:Interdependence}


Based on the Nernst law, we know that the difference between the external and internal Na and K concentrations maintains a diffusion potential difference between the two compartments. Furthermore, HH has already measured an electrical potential difference between the two sides of the membrane. It is important, however, that the latter is not a potential difference (a voltage drop) due to some kind of "leakage current", as HH assumed, but rather the capacitor voltage due to the charges accumulating on the two sides of the membrane, which is therefore proportional to the total concentration. (This voltage also exists when the neuron itself is no longer metabolically functioning, dead; for a review, see~\cite{lingrevolution:1992}.) For clarity, we omit the calculation of the parameters $\theta$ and $\kappa$; they can be derived from theoretical solutions (such as~\cite{VeghRestingPotential:2026}) or experimental data.

The neuron can be in electrical equilibrium on both sides if the sum of the Nernst voltages and the membrane voltage is zero, i.e.
\[
V_{Na} + V_{K} + V_{M} = 0
\]
This equation has two unknowns; it has no specific solution.
A change in one concentration triggers a change in the other
concentration, which can be expressed mathematically by a \href{https://en.wikipedia.org/wiki/Lambert%20W%20function}{Lambert's W function}.

Assuming a quasi-static state and constant concentrations in the external compartment,

\[
\underbrace{\frac{RT}{F}\bigl( ln{\frac{C_{Out}^{Na}}{C_{In}^{Na}}}
	+ ln{\frac{C_{Out}^{K}}{C_{In}^{K}}} \bigr)}_{diffusional}
+\underbrace{\kappa\times\frac{{C_{In}^{Na}}+{C_{In}^{K}}}{C_{Membrane}}}_{electrostatic}
= 0
\]

Transformed:
\[
\bigl( ln{\frac{C_{Out}^{Na}}{C_{In}^{Na}}}
+ ln{\frac{C_{Out}^{K}}{C_{In}^{K}}} \bigr)
=-\underbrace{\frac{\kappa\times F}{R\times T\times C_{Membrane}}}_{\theta} \times(C_{In}^{Na}+C_{In}^{K})
\]
which can be shaped to
\[
ln{\biggl(\frac{C_{Out}^{Na}\times C_{Out}^{K}} 
{C_{In}^{Na}\times C_{In}^{K}} }\biggr) = -\theta\times (C_{In}^{Na}+C_{In}^{K})
\]
Equivalent to this is
\[
\frac{C_{Out}^{Na}\times C_{Out}^{K}}
{C_{In}^{Na}\times C_{In}^{K}}
= \exp{(-\theta\times (C_{In}^{Na}+C_{In}^{K}))}
= e^{(-\theta\times (C_{In}^{Na}))}\times e^{(-\theta\times (C_{In}^{K}))}
\]
Converted towards Lambert's W-function:
\[
\frac{C_{Out}^{Na}\times C_{Out}^{K}}
{C_{In}^{Na}\times e^{-\theta\times C_{In}^{Na}}}
= C_{In}^{K}\times e^{-\theta\times C_{In}^{K}}
\]
\[
\theta\times\frac{C_{Out}^{Na}\times C_{Out}^{K}}
{C_{In}^{Na}\times e^{-\theta\times C_{In}^{Na}}}
= \underbrace{(\theta\times C_{In}^{K})\times e^{-\theta\times C_{In}^{K}}}_{z=w\times e^{w}\ \Rightarrow w = W(z)}
\]
We arrive at
\[ 
W\bigl(\textcolor{red}{C_{In}^{K}}\bigr) =\theta\times\frac{C_{Out}^{Na}\times C_{Out}^{K}} 
{\bigl(\theta\times\textcolor{red}{C_{In}^{Na}}\times e^{-\theta\times \textcolor{red}{C_{In}^{Na}}}\bigr)}
\]

The Lambert W-function is the inverse of the function \(f(w) = w e^w\), so it gives the solution to the equation \(z = w e^w\) (w = W(z)). Since it cannot be expressed in closed form with elementary functions, its value can be calculated using numerical approximation methods (iteration) or series expansion; e.g., a

\[w_{n+1}=w_{n}-\frac{w_{n}e^{w_{n}}-z}{e^{w_{n}}(w_{n}+1)}\]
 Newton-Raphson method. (Standard library routine.)

%

\begin{figure}[htbp]
	\includegraphics[width=.9\columnwidth]{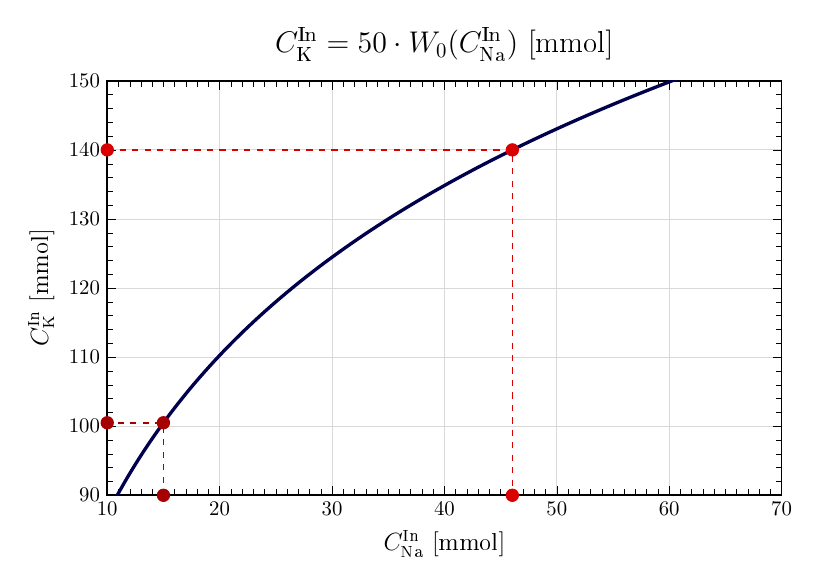}
	\caption{Application of the Lambert W function to convert between intracellular Na and K concentrations.\label{fig:LambertW} The function appears frequently elsewhere in nature.\cite{LampertFunction:1996}
	}
\end{figure}

We assumed that the extracellular concentration is constant; by varying it, we can measure a series of curves. The actual numbers of the curve are only
approximations; they are based only on a parameter estimate.
The curve
\begin{itemize}
	\item essentially gives the relationship of intracellular bulk concentrations. Knowing $\theta$ and $\kappa$
	it can be calculated from natural constants
	\item explains the technique of maintaining the resting potential
	\item refutes the GHK model
	\item shows the operation of the Na/K pump
	\item refutes the existence of the delayed outward K+ current
	\item proves the existence of the layer of life.
\end{itemize}

\section{Results and discussion}
\textbf{Na-K pump.} Diffusional ion currents realize both charge and mass flow; therefore, the local concentrations differ from the bulk concentration, which forces the operation of the pump processes, since the slowness of the diffusion processes allows the equilibrium to be restored only slowly. The system does not have a stable equilibrium state.
The two concentrations are connected by the capacitor,
also transforming the voltage. The voltage term can change due to micro- and macro-fluctuations. A change in one concentration
pulls the value of the other from the equilibrium curve, so the system tries to return to the equilibrium curve by changing the other concentration accordingly. Na and K actually flow through the channel simultaneously; in a direction depending on the position relative to the equilibrium position, mostly alternately,
and only with a very low intensity. Since local concentrations
determine the process, the current flows all the time; not only across the membrane, but also inside the compartments.


\textbf{Selective ion channel.}
Since the diffusional force is atom-selective, at appropriate concentrations
only one type of ion passes through (more precisely, mostly one type of ion). That is, mysterious protein mechanisms do not ensure selectivity, but rather concentration and potential gradients do. The neuron tries to
reach the equilibrium state in the phase space of concentrations
in the shortest way. The path to get there depends on the boundary conditions.
For example, the influx of Na from the synapses continuously increases the Na concentration, therefore forcing the K concentration to increase,
which in turn increases the membrane voltage.

%

\textbf{Ion channel control.}
The change in diffusion and electric fields reverses the direction of the resulting
electric field, so the ion layer
acts as a kind of electrical controller, opening and closing
the ion channel. Opening is caused by a change in the thermodynamic driving force caused by the inflowing Na current, and closing is caused by the slowness of the ions, stopping the logistics: the ions
cannot reach the entrance of the channel fast enough.


\textbf{Delayed K+ current.}
The AP increases the Na concentration drastically, i.e., the equilibrium position (with unchanged K concentration)
immediately shifts to a value far below the equilibrium curve.
On the one hand, the Na and K gradients towards the equilibrium position
are created immediately, so both currents must start \textbf{immediately} (or, at least simultaneously). On the other hand,
they must move towards the equilibrium state, which involves an increase in the K concentration and a decrease in the Na concentration. So K must flow inward, not outward. (In the famous direct demonstration~\cite{HodgkinHuxleyCurrent:1952} experiment, 
the "clamping" changed the value of the term $V_M$, so it shifted the equilibrium diagram line toward lower K values. In such a case, a really outward K current can be observed.)


\textbf{Resting potential.}

The resting potential is ensured by the fact that the concentration of the Na and K solutions is set in accordance with this relationship in such a way that the sum of the Nernst voltages can counteract the electrostatic voltage generated by the ions absorbed on the surface of the membrane.
Ion channels maintain the resting potential, but
its value is determined by the parameters $\theta$ and $\kappa$ of the Lambert W-function, which in turn depend on the membrane thickness
and concentrations. The permeability of the channels only affects the speed of reaching the resting state. In Fig.~\ref{fig:LambertW}, the function
shows the natural state, which is formed by the permeable membrane and salt solutions. The electrical term
can also include an external voltage (clamping).

\textbf{Other changes}
The potential can change not only due to ion channel activity; current can also flow in from synapses and due to clamping.
When the Na current reaches a critical value (and the resulting increased
voltage exceeds the threshold value), a strong Na influx starts
through the ion channels. Slowly, the phase space state described by the curve
is restored. This, of course,
changes the curve; its observable effect is the \gls{AP}.


\textbf{Layer of life.} In the normal state, Na ions should be able to penetrate the intracellular segment, because the diffusion field across the ion channel is significantly larger than the resultant force field in the intracellular space. However, if they do, then due to the Faraday cage nature of the intracellular part (due to the mutual repulsion of the newly arrived ions), they practically remain on the membrane's surface (at that distance they stop immediately after exiting the channel). This increases electrostatic repulsion at the membrane and increases the local Na concentration, which reduces the diffusion driving force through the channel. There is an influx until the
electrostatic potential can no longer balance the diffusion gradient. At this point, the concentration equalization stops and only the "pump" works.

\textbf{The need for Na/K pumps}

In mammals, the "bulk" concentrations are 15 and 140 [mmol]. However, the curve relates concentrations at the ion channel exit. As shown in Fig.~\ref{fig:LambertW}, based on the "bulk" Na concentration of 15, the "bulk" K concentration should be about 102.  For the "bulk" concentration of K to be 140, the "local" Na concentration should be about 52 to maintain equilibrium. This means that the "stopped" Na ions increase the local Na concentration well above the "bulk" concentration.
See also the argument 'pump energetics' in paper~\cite{PumpTheoryCritical:2026}.

\backmatter

\section*{Declarations}

Some journals require declarations to be submitted in a standardised format. Please check the Instructions for Authors of the journal to which you are submitting to see if you need to complete this section. If yes, your manuscript must contain the following sections under the heading `Declarations':

\begin{itemize}
\item Funding This project received no funding
\item Conflict of interest/Competing interests N/A
\item Ethics approval and consent to participate N/A
\item Consent for publication N/A
\item Data availability N/A
\item Materials availability N/A
\item Code availability N/A
\item Author contribution N/A
\end{itemize}


%
\end{document}